\documentclass{article}

\usepackage{arxiv}

\usepackage[utf8]{inputenc} 
\usepackage[T1]{fontenc}    
\usepackage{hyperref}       
\usepackage{url}            
\usepackage{booktabs}       
\usepackage{amsfonts}       
\usepackage{nicefrac}       
\usepackage{microtype}      
\usepackage{graphicx}
\usepackage{amsmath}
\usepackage{natbib}
\usepackage{xcolor}

\title{Role Separation in Scientific Computing with Agentic AI: Splitting Human-Verified Baselines from Hardware-Specialized Accelerated Code}

\author{
  Jean Rabault$^*$ \\
  IT Department \\
  Norwegian Meteorological Institute, Oslo, Norway \\
  \texttt{jean.rblt@proton.me} \\
  \And
  Kristian Holme$^*$ \\
  Department of Mathematics, Section for Mechanics \\
  University of Oslo, Norway \\
  \And
  Bernat Font \\
  Faculty of Mechanical Engineering \\
  Delft University of Technology, Netherlands \\
  \And
  Mikael Mortensen \\
  Department of Mathematics, Section for Mechanics \\
  University of Oslo, Norway \\
}

\begin{document}

\maketitle

\begingroup
\renewcommand{\thefootnote}{}
\footnotetext{$^*$: both authors contributed equally to this work.}
\endgroup

\begin{abstract}
Compute efficiency and wall-clock speed are critical across numerical simulation, from climate and weather prediction to computational fluid dynamics (CFD). A long-standing tension in scientific computing is that code written to mirror the mathematics, which domain scientists can read, verify, and extend, is rarely the code that runs fastest on a given machine: peak performance typically requires restructuring the computation around the memory hierarchy of the target hardware, as in hand-tuned BLAS micro-kernels or the machine-specific autotuning of FFTW. Decades of frameworks, compilers, and domain-specific languages (DSLs) have tried to bridge this gap by separating the numerical specification from its optimized implementation. Some reach very high performance for the patterns they target, but each requires substantial specialist effort to build and maintain, and many research codes are instead written directly in a human-friendly style that leaves performance unexploited.

We propose to hand the latter part of this separation, producing the optimized implementation, to agentic AI. Humans write and maintain readable, hardware-agnostic code that stays close to the mathematics; this code is verified and validated and tested, and serves as the trusted baseline. Agentic AI, steered by a human, then rewrites and optimizes it for specific hardware and a specific use case in an automated benchmark-and-verify loop. The result is specialized to its target, but always checked against the baseline. Unlike workflows that generate code from a natural-language specification, this keeps a human-verified numerical reference, so one clean scientific codebase can coexist with disposable, hardware-specific versions. Because regenerating the optimized code is cheap, it can be treated like compiler output and regenerated whenever the baseline or the hardware changes.

To illustrate this, we start from \texttt{WaterLily.jl} with \texttt{BiotSavartBCs.jl}, a lean, just-in-time (JIT) compiled, GPU-native CFD solver written in Julia. An agentic AI-driven rewrite specialized to NVIDIA GPUs (\texttt{TurboLily.jl}) runs 3-10$\times$ faster per time step across a standard benchmark suite, typically around 5$\times$. This holds on four GPUs, from the A10 to the recent GH200, and on large grids (6.7$\times$ at 509.6 million cells). The results agree with the original solver within solver tolerance and chaotic-ensemble spread. Producing this code took about one work-week of intermittent human steering and roughly 300~USD in tokens, without first building a dedicated compiler or DSL.
\end{abstract}

\section{Introduction}

In scientific computing, readability and performance often pull in different directions: code that a domain scientist can read and check against the equations is often not the code that runs fastest. This tension is as old as electronic computing itself, going back to early debates over whether to automate translating programs into machine code (see the historical perspective in Appendix~\ref{app:historical_perspective}). On modern central processing units (CPUs), graphical processing units (GPUs), and other accelerators, performance depends on hardware features such as cache capacity, register pressure, and memory bandwidth \citep{lamarca1999influence,yi2024study}. Exploiting these features requires implementation choices that the mathematics does not specify, that differ between architectures, and that few domain scientists have the time to learn. Hand-specialized code therefore remains common where performance matters most, from optimized BLAS micro-kernels to the custom communication kernels of DeepSeek-V3 \citep{deepseek2024v3}, and readable and fast versions of the same method often end up as separate codes, frequently in separate languages (the two-language problem \citep{bezanson2017julia}). Because maintaining such parallel code is expensive and prone to drift, a recurring answer has been to make the separation explicit, as a separation of concerns between the numerical description and its optimized implementation. Examples include the Met Office's LFRic model \citep{adams2019lfric,porter2018psykal} and the PSyclone, GT4Py, and Loki tools for weather and climate codes; domain-specific languages such as FEniCS, Firedrake, Devito \citep{luporini2020devito,louboutin2019devito}, and PyFR \citep{witherden2014pyfr,wozniak2016gimmik}, which generate optimized low-level code from a mathematical description; Halide \citep{ragan-kelleyHalideDecouplingAlgorithms2017}; and array compilers such as XLA/JAX, \texttt{Reactant.jl}, and Triton, several of which also target many kinds of hardware. Portability layers such as Kokkos, SYCL, OpenACC, and \texttt{KernelAbstractions.jl} \cite{trott2021kokkos,alpay2020sycl,wienke2012openacc,Churavy_KernelAbstractions_jl} focus on that aspect alone, letting one source run on many devices while leaving kernel boundaries and data layout to the programmer \citep{leppanen2022cross,klepl2024abstractions}. Such tools can reach very high performance on the patterns they target, but often only with expert-written transformations or lower-level code that moves away from the mathematical description, and they take substantial specialist effort to build and maintain; many scientific codes therefore prioritize readability and maintainability, leaving some performance unexploited.

Recent coding agents built on large language models may change this trade-off, because much of the specialist effort that makes optimized code expensive is the kind of work they can take over. They have been used to write and optimize GPU kernels, as in KernelBench \citep{ouyang2025kernelbench}, the Sakana AI CUDA Engineer (whose initial speedup claims were revised after flaws in its evaluation were found \citep{lange2025robust}), and AlphaEvolve \citep{novikov2025alphaevolve}, and in scientific computing to write parallel code \citep{nichols2024parallel}, translate legacy code \citep{dhruv2025translation}, port large models to GPUs \citep{koldunov2026ocean,hoshino2026validation}, and develop complete DNS solvers \citep{toosi2027veta}. This work also highlights the importance of careful verification, since weak correctness checks can inflate apparent speedups \citep{zhangKernelBenchVerifiedLLMGeneratedKernels2026}.

Here, we propose to let agentic AI take over the optimized-implementation side of this separation, directly for a given solver, case, and hardware, without first building a compiler or DSL. This leads to two roles:
\begin{itemize}
    \item \textbf{Human-written code (trusted baseline):} Domain scientists write (possibly with AI help) clean, high-level, hardware-agnostic code focused on physics, numerical methods, and verification and validation (V\&V), in whatever language, abstraction, or DSL suits them (here, Julia with \texttt{KernelAbstractions.jl}). Its goal is to be correct and easy to reason about, not to be fast on any particular hardware. Once verified and validated against analytical solutions, reference simulations, and experiments, it serves as the \emph{trusted baseline}. For nonlinear PDEs, turbulence, and chaotic systems, where formal end-to-end verification is infeasible, keeping such a human-readable reference is essential, and it distinguishes this approach from workflows that generate code directly from a natural-language specification.
    \item \textbf{Agent-optimized code (performance specialization):} Coding agents rewrite and optimize the solver for the target hardware and case in an automated benchmark-and-verify loop. Because this code is checked against the baseline rather than derived from it by a compiler that must preserve exact semantics, it only needs to meet the requirements of the use case: it may change data layouts, fuse operations across the whole time step, change the iterative solver, implement only the features needed, and exploit features of a single hardware generation, as long as results agree with the baseline within tolerance (tight tolerances or perturbed-reference ensembles account for floating-point non-associativity and chaos). The resulting code is specialized and harder to read (what counts as hard to read is partly subjective; by this we mean code whose structure follows performance considerations rather than the equations it implements, see also the historical perspective in Appendix~\ref{app:historical_perspective}), and its correctness is established empirically rather than guaranteed by construction, but it can be regenerated whenever the baseline or the hardware changes, much like compiler output.
\end{itemize}
This is made possible by coding agents that can program, test, and benchmark autonomously at low cost, an idea similar in spirit to Karpathy's Autoresearch experiment \citep{karpathy2026autoresearch}, applied here to the speed of numerical code rather than of LLM training.

\begin{figure}
    \centering
    \includegraphics[width=\linewidth]{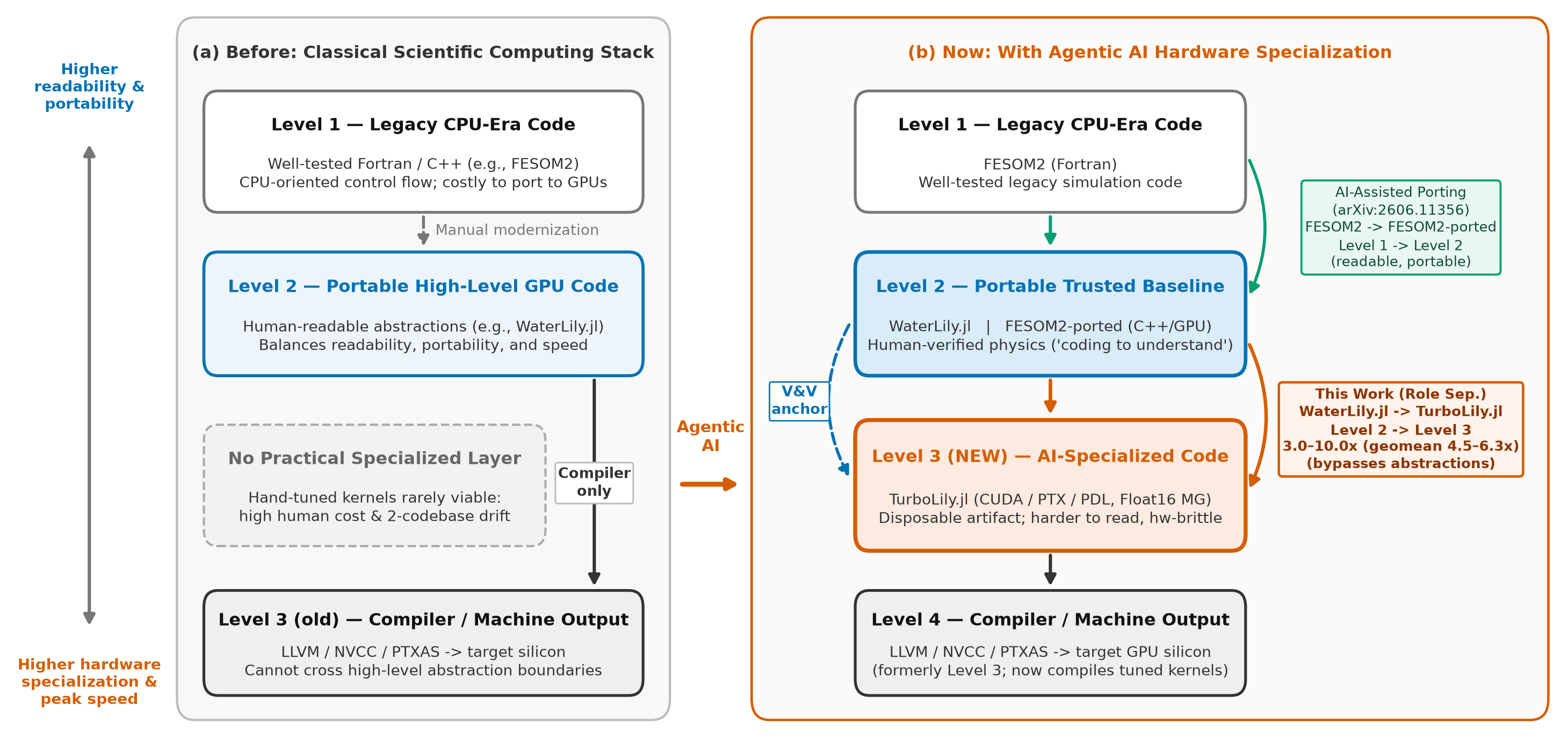}
    \caption{Codebase hierarchy before and after agentic AI hardware specialization. (a) In the classical scientific computing stack, maintaining a hand-tuned intermediate layer between readable Level-2 code and the compiler was rarely viable due to human cost and two-codebase drift. (b) With agentic AI, Level~3 becomes a practical, disposable layer of hardware-specialized source code anchored by V\&V to the Level-2 human-verified trusted baseline, pushing compiler output to Level~4. Whereas recent AI-assisted porting of FESOM2 \citep{koldunov2026ocean} moves from Level~1 to Level~2, the present work pushes from an already GPU-native Level-2 baseline (\texttt{WaterLily.jl}) to Level~3 (\texttt{TurboLily.jl}), and shows that significant $\sim$5$\times$ speedups are thus achievable.}
    \label{fig:hierarchy}
\end{figure}

This paradigm induces a four-level hierarchy of scientific codebases ordered from readable, general code to hardware-specialized code (Figure~\ref{fig:hierarchy}). In the classical stack, legacy CPU-era codes (Level~1) or modern, high-level GPU-capable codes written for readability, e.g.\ with kernel abstractions or DSLs (Level~2) sit directly above compiler-generated machine code (formerly Level~3), because hand-tuning an intermediate specialized layer was rarely cost-effective. Agentic AI introduces a new practical Level~3: AI-generated, throw-away, low-level specialized source code anchored to a Level-2 trusted baseline, pushing compiler output to Level~4. Crucially, Level-3 code is treated as disposable: when physics requirements or target hardware change, it is regenerated from Level~2 rather than hand-maintained. Recent work on AI-assisted porting of the FESOM2 ocean model \citep{koldunov2026ocean} uses a generally similar incremental, reference-validated procedure, but operates from Level~1 to Level~2, translating legacy CPU Fortran into readable, portable GPU C++ with kernel abstractions. By contrast, in the following, we start from an already GPU-native Level-2 solver and push to Level~3, demonstrating that substantial performance headroom remains beyond readable, high-level code.

We test this methodology empirically on computational fluid dynamics (CFD), specifically the three-dimensional incompressible Navier-Stokes equations \citep{temam2001navier}. This system is strongly nonlinear, non-local through the elliptic pressure Poisson equation, sensitive to perturbations in turbulent regimes, and contains dynamics key to, e.g., industrial, atmospheric or oceanic flows. As our Level-2 trusted baseline, we use \texttt{WaterLily.jl} (WL) \citep{WeymouthFont2025} together with \texttt{BiotSavartBCs.jl} (BSBC) \citep{weymouth2024biot}; \texttt{TurboLily.jl} is abbreviated TL below. Unlike legacy CPU codes, \texttt{WaterLily.jl} is a modern, lean ($\sim$2k lines of code, LOC), JIT-compiled Julia solver built from the ground up for structured Cartesian grids and GPUs via \texttt{KernelAbstractions.jl} \citep{Churavy_KernelAbstractions_jl,Churavy2024}. It avoids the two-language problem and deliberately prioritizes readability, generality, and automatic differentiation: each discrete operator is written as its own short, portable kernel that closely mirrors the corresponding equation. This makes it a realistic and well-engineered baseline for our question, representative of how a careful research group writes a modern GPU solver, but not a code tuned for peak single-GPU throughput. Here, we apply the optimization methodology discussed above and we show that by sacrificing readability, generality, portability, and automatic differentiation in an agentic CUDA rewrite (\texttt{TurboLily.jl}), we obtain 3.04-10.00$\times$ time-step speedups across 17 standard benchmark cases (geometric mean 4.53-5.35$\times$ across GH200, A100 PCIe/SXM4, and A10) and maintain 6.7$\times$ speedup up to 509.6M cells on a single GH200. This effectively demonstrates that there is significant performance to gain from applying the general paradigm presented in Figure~\ref{fig:hierarchy}.

This paper is organized as follows. Section~\ref{sec:methodology} describes the baseline and specialized solvers, scope trade-offs, benchmark suite, verification strategy, and agentic workflow. Section~\ref{sec:results} presents the speedup, validation, attribution, and Roofline performance model \citep{williams2009roofline} results, followed by a discussion of hardware brittleness, two-codebase drift, limitations, and implications for legacy scientific codes. Section~\ref{sec:conclusion} summarizes our findings and outlines future directions.

\section{Methodology}
\label{sec:methodology}

\subsection{Baseline and Specialized Solvers}

The trusted baseline comprises \texttt{WaterLily.jl}, at a development version that fixes a GPU performance regression in release 1.12.0 and performs within about 2\% of the later release 1.13.0, and \texttt{BiotSavartBCs.jl} version 1.2.0. The AI-written \texttt{TurboLily.jl} (commit \texttt{a6895d2}) keeps WaterLily's top-level interface but rewrites the core solver routines in \texttt{CUDA.jl}. All experiments use single precision (FP32), Julia 1.13.4, \texttt{CUDA.jl} 6.6.0, and \texttt{KernelAbstractions.jl} 0.10.9. \texttt{TurboLily.jl} targets single-GPU, single-precision forward simulation, without double precision, automatic differentiation, or multi-GPU support. It has two CUDA backends, selected automatically from the detected GPU. The \texttt{:generic} backend is a straightforward kernel set with one thread per grid cell and is used on GPUs such as the A10. The \texttt{:tiled} backend is used on data-center GPUs with high-bandwidth memory (A100, GH200); there, neighbouring threads also share data through warp shuffles and shared memory, and the fast multipole method (FMM) for the Biot-Savart boundary conditions uses precomputed weight tables. \texttt{TurboLily.jl} solves the same discrete equations as the baseline, with the same operators, boundary conditions, and solver tolerances; what differs is how the solution is computed. In particular, the \texttt{WaterLily.jl} multigrid solver uses Jacobi pre-smoothing and red-black Gauss-Seidel (RBGS) post-smoothing in single precision, whereas \texttt{TurboLily.jl} uses a cheaper RBGS pre-smoother and stores fine-grid corrections in scaled half precision. Together with changes in floating-point evaluation order, this means results are not bit-for-bit identical but agree within solver tolerance, which we establish through tight-tolerance and perturbed-ensemble validation (Section~\ref{sec:verification}).

\subsection{Numerical Methods, Benchmark Suite, and Hardware}

Both solvers integrate the incompressible Navier-Stokes equations on staggered Cartesian grids using QUICK (quadratic upstream interpolation for convective kinematics)/central-difference advection, the boundary data immersion method (BDIM) for immersed bodies, a predictor-corrector projection step, an adaptive-$\omega$ geometric multigrid Poisson solver, and FMM Biot-Savart far-field boundary conditions under Courant-Friedrichs-Lewy (CFL) time-step control \citep{WeymouthFont2025}.

Performance is evaluated on the 17 GPU-compatible three-dimensional cases of the \texttt{WaterLily-Benchmarks} suite (\texttt{f6034df}), spanning 66k to 18.9M cells in seven configurations (Table~\ref{tab:benchmark_cases}; \texttt{cylinder-biotsavart} is excluded because \texttt{TurboLily.jl} does not support periodic Biot-Savart domains). To test larger problems, we also run up to 13 refined grids (4.2M to 509.6M cells), initialized by interpolating the suite's developed-flow checkpoints onto the finer grid. Cases are named \texttt{case:log2p}, where \texttt{log2p} is the suite's resolution parameter. What it sets differs between cases (for the sphere and cylinder, $2^{\texttt{log2p}}$ cells per diameter; for the TGV, $2^{\texttt{log2p}}$ cells per side of the domain; for the donut and jellyfish, a fixed fraction of $2^{\texttt{log2p}}$ per body radius). Increasing it by one always doubles the resolution in each direction. Table~\ref{tab:benchmark_cases} also lists the refined grids. Figure~\ref{fig:validation_gallery} shows a representative subset (\texttt{donut}, \texttt{tgv}, \texttt{sphere}, and \texttt{jellyfish}).

\begin{table}
    \centering
    \scriptsize
    \setlength{\tabcolsep}{3.2pt}
    \caption{Summary of the 7 benchmark configurations from \texttt{WaterLily-Benchmarks} (\texttt{f6034df}), totaling 17 standard cases (66k-18.9M cells) and up to 13 refined grids (4.2M-509.6M cells). Names follow \texttt{case:log2p} (\texttt{log2p} sets the resolution; see Section~\ref{sec:methodology}). Refined grids are 2--4$\times$ finer per direction than the finest standard case.}
    \label{tab:benchmark_cases}
    \begin{tabular}{llllll}
        \toprule
        Configuration & Physics / BCs / Body & Domain & Re & Standard (\texttt{log2p}; cells) & Refined (cells) \\
        \midrule
        \texttt{tgv}               & 3D TGV, free-slip box        & $\pi^3$ & 1600 & \texttt{:6, :7, :8} (262k, 2.1M, 16.8M) & \texttt{:9} (134.2M) \\
        \texttt{tgv-periodic}      & 3D TGV, periodic box         & $(2\pi)^3$ & 1600 & \texttt{:6, :7} (262k, 2.1M) & \texttt{:8} (16.8M) \\
        \texttt{sphere}            & Static sphere, free-slip     & $16D\times6D\times6D$ & 3700 & \texttt{:3, :4, :5} (295k, 2.4M, 18.9M) & 4 grids, 36.9M--509.6M \\
        \texttt{sphere-biotsavart} & Static sphere, Biot-Savart   & $16D\times6D\times6D$ & 3700 & \texttt{:3, :4} (295k, 2.4M) & 18.9M, 63.7M, 151.0M \\
        \texttt{cylinder}          & Moving cylinder, free-slip   & $9D\times6D\times2D$ & 1000 & \texttt{:4, :5} (442k, 3.5M) & \texttt{:6} (28.3M) \\
        \texttt{donut}             & Static torus, free-slip      & $8R\times4R\times4R$ & 1000 & \texttt{:5, :6} (66k, 524k) & \texttt{:7, :8} (4.2M, 33.6M) \\
        \texttt{jelly-biotsavart}  & Deforming jelly, Biot-Savart & $1.5R\times1.5R\times6R$ & 500 & \texttt{:5, :6, :7} (131k, 1.0M, 8.4M) & \texttt{:8} (67.1M) \\
        \bottomrule
    \end{tabular}
\end{table}

Benchmarks are run on four NVIDIA GPUs: GH200 (96~GB HBM3), A100 PCIe and A100 SXM4 (80~GB each), and A10 (24~GB), with an RTX~2080~Ti used during development. The speedup attribution and Roofline analysis in Section~\ref{sec:attribution} are done on an H200 NVL (141~GB HBM3e), with the attribution repeated on the A10. The time series of Figure~\ref{fig:validation_gallery} were run on an A10 and the ensembles of Figure~\ref{fig:validation_ensembles} on GH200. Each benchmark runs in a separate process from a checkpoint, with at least 50 steps and 2~s of warm-up followed by five timed runs of 20-25 steps. Repeated reference runs on the same GPU model agree within about 1\% on grids of 2M cells or more and within 2-7\% on the smallest grids.

\subsection{Multi-Layer Verification Against the Trusted Baseline}
\label{sec:verification}

\texttt{WaterLily.jl}, \texttt{BiotSavartBCs.jl}, and the underlying boundary data immersion method (BDIM) have been verified and validated against analytical solutions, reference benchmarks, and experiments \citep{WeymouthFont2025}, and serve as the trusted baseline. We check \texttt{TurboLily.jl} in two ways: by code-to-code verification, showing that it reproduces the baseline within solver tolerance, and by validation against analytical and published reference data, as was done for the baseline. This is done through four layers of tests:
\begin{enumerate}
    \item \textbf{Side-by-side tests (\texttt{test/runtests.jl}):} Steps \texttt{TurboLily.jl} on the GPU alongside \texttt{WaterLily.jl}/\texttt{BiotSavartBCs.jl} on the CPU for all supported features on both backends, requiring agreement within solver tolerance, plus bitwise repeatability checks.
    \item \textbf{Reference test suite (\texttt{test/waterlily\_suite.jl}):} Runs \texttt{WaterLily.jl}'s own analytical and simulation tests on \texttt{TurboLily.jl}.
    \item \textbf{Tight-tolerance perturbed-reference tests (\texttt{test/long\_tests.jl}):} Runs 21 configurations for 6-40 time steps at \texttt{tol=1e-5} on both backends, and requires \texttt{TurboLily.jl} to stay within a small multiple of the difference between two reference runs whose initial velocities differ by a $10^{-6}$ perturbation.
    \item \textbf{Long-run comparison (\texttt{scripts/validation/}):} Compares long-run drag, lift, Strouhal number, and TGV energy dissipation against both reference codes and published data. Here, $\delta$-perturbed runs add uniform noise of amplitude $10^{-6}$ to the initial velocity, and each ensemble consists of one unperturbed and several perturbed members.
\end{enumerate}
Trust is established only for the tested cases and parameter regimes, all the more since agent-written tests can share blind spots with agent-written code \citep{zhangKernelBenchVerifiedLLMGeneratedKernels2026} and the changed smoother is not formally proven equivalent. Applying \texttt{TurboLily.jl} to a new configuration therefore requires first checking it against the baseline, falling back to the baseline if a discrepancy appears.

\subsection{Agentic Workflow and Effort}

One developer steered coding agents (\texttt{Claude Code} using Opus~5.5, Sonnet~5.5, and Fable~5.2; \texttt{Antigravity CLI} using Gemini~4~Neon) to rewrite the solver over $\sim$100+ commits. Total human effort was roughly one work-week of intermittent steering, with $\sim$300~USD in token costs. Most optimization proceeded via overnight benchmark-and-verify loops gated by automated tests, persistent kernel lessons recorded in \texttt{AGENTS.md}, and an independent review agent that caught subtle edge-case defects (including a thin-grid buffer overrun and an odd-periodic smoother race). The agents were instructed to optimize for speed subject only to agreement with the baseline, with no constraint on code length or readability. The complete source code, benchmarks, and validation scripts are open source at \url{https://github.com/KristianHolme/TurboLily.jl}.

\section{Results and Discussion}
\label{sec:results}

\subsection{End-to-End Speedups and Hardware Sensitivity}\label{sec:speedups}

\begin{figure}
    \centering
    \includegraphics[width=\linewidth]{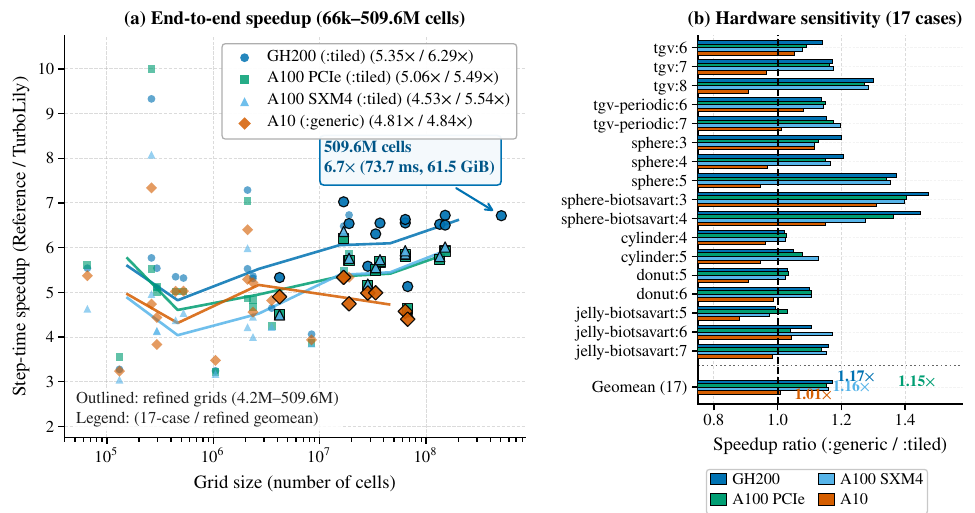}
    \caption{End-to-end time-step speedups and architectural sensitivity. (a) Speedup relative to \texttt{WaterLily.jl}/\texttt{BiotSavartBCs.jl} across 66k-509.6M cells on GH200, A100 PCIe, A100 SXM4, and A10; outlined markers denote refined grids, with speedups reaching 6.7$\times$ at 509.6M cells on GH200. (b) \texttt{:tiled}/\texttt{:generic} time-step ratio across the 17 standard cases: \texttt{:tiled} adds 1.15-1.17$\times$ on both A100 GPUs and the GH200 (more on larger grids and Biot-Savart cases), whereas on A10 the two backends are tied on average and \texttt{:tiled} is slower on every large free-slip grid, illustrating that the best backend depends on GPU and problem size.}
    \label{fig:speedups}
\end{figure}

Across the 17 standard cases, \texttt{TurboLily.jl} is 3-10$\times$ faster per time step than the baseline, with geometric means of 4.5-5.4$\times$ on the four GPUs (Table~\ref{tab:summary_speedups}, Figure~\ref{fig:speedups}a). The largest per-case speedups occur on some of the small grids, while the typical speedup is somewhat higher on large grids: on the refined grids the geometric means are 4.8-6.3$\times$, and the largest grid (509.6M cells) runs 6.7$\times$ faster on GH200. The variation with grid size has three causes. On small grids (up to about 300k cells), the many separate kernel launches and synchronizations of \texttt{WaterLily.jl} leave the GPU idle for more than half of each step, which \texttt{TurboLily.jl} largely removes through fused kernels and CUDA graphs. At intermediate sizes, the speedup dips as this overhead shrinks and the working sets outgrow the L2 cache, and on large grids both codes are limited by memory bandwidth and the speedup levels off.

Most of the speedup comes from the \texttt{:generic} backend, which uses no architecture-specific tiling and alone accounts for most of the total speedup on the GH200 and both A100 GPUs (about 90\% on a logarithmic scale). The \texttt{:tiled} backend adds about 1.2$\times$ on these HBM-equipped GPUs (about 1.3$\times$ on refined grids) by reusing data between threads. On the A10 the two backends tie on average, with \texttt{:tiled} faster on small grids and slower on large ones, so the automatic selection keeps the A10 on \texttt{:generic} (Figure~\ref{fig:speedups}b).

We also measured the GPU energy per step on the A10 with NVML, using the \texttt{:generic} backend (board energy only, excluding the host). On grids of 4.2M cells and above, both codes run at the A10's 150~W power limit, so the energy per step falls by the same factor as the step time (4.3-4.7$\times$). On the smallest grid (66k cells), \texttt{WaterLily.jl} leaves the GPU partly idle between kernel launches and draws 79~W, whereas \texttt{TurboLily.jl} keeps it busier at 98~W. Because \texttt{TurboLily.jl} finishes 6.9$\times$ faster, it still uses 5.6$\times$ less energy per step.

\begin{table}
    \centering
    \footnotesize
    \setlength{\tabcolsep}{2.8pt}
    \caption{Summary of \texttt{TurboLily.jl} time-step speedups relative to \texttt{WaterLily.jl} and \texttt{BiotSavartBCs.jl} across four NVIDIA GPUs, including 17 standard cases (66k-18.9M cells), refined grids (4.2M-509.6M cells), and the \texttt{:tiled}/\texttt{:generic} backend ratio (geometric mean over the 17 standard cases / refined grids).}
    \label{tab:summary_speedups}
    \begin{tabular}{llcccccc}
        \toprule
        GPU & Backend & 17-case & 17-case & Refined & Refined & Refined & \texttt{:tiled}/\texttt{:generic} \\
            & (\texttt{:auto}) & range & geomean & grids & range & geomean & (17-case / refined) \\
        \midrule
        GH200 (96~GB)  & \texttt{:tiled}   & 3.24-9.33$\times$  & 5.35$\times$ & 13 (4.2M-509.6M) & 5.13-7.03$\times$ & 6.29$\times$ & 1.17$\times$ / 1.36$\times$ \\
        A100 PCIe (80~GB)  & \texttt{:tiled}   & 3.21-10.00$\times$ & 5.06$\times$ & 11 (4.2M-151.0M) & 4.50-6.20$\times$ & 5.49$\times$ & 1.15$\times$ / 1.32$\times$ \\
        A100 SXM4 (80~GB)  & \texttt{:tiled}   & 3.04-8.08$\times$  & 4.53$\times$ & 11 (4.2M-151.0M) & 4.50-6.36$\times$ & 5.54$\times$ & 1.16$\times$ / 1.32$\times$ \\
        A10 (24~GB)        & \texttt{:generic} & 3.23-7.34$\times$  & 4.81$\times$ & 7 (4.2M-67.1M)   & 4.40-5.33$\times$ & 4.84$\times$ & 1.01$\times$ / -- \\
        \bottomrule
    \end{tabular}
\end{table}

\subsection{Agreement with the Baseline and Reference Data}

\begin{figure}
    \centering
    \includegraphics[width=\linewidth]{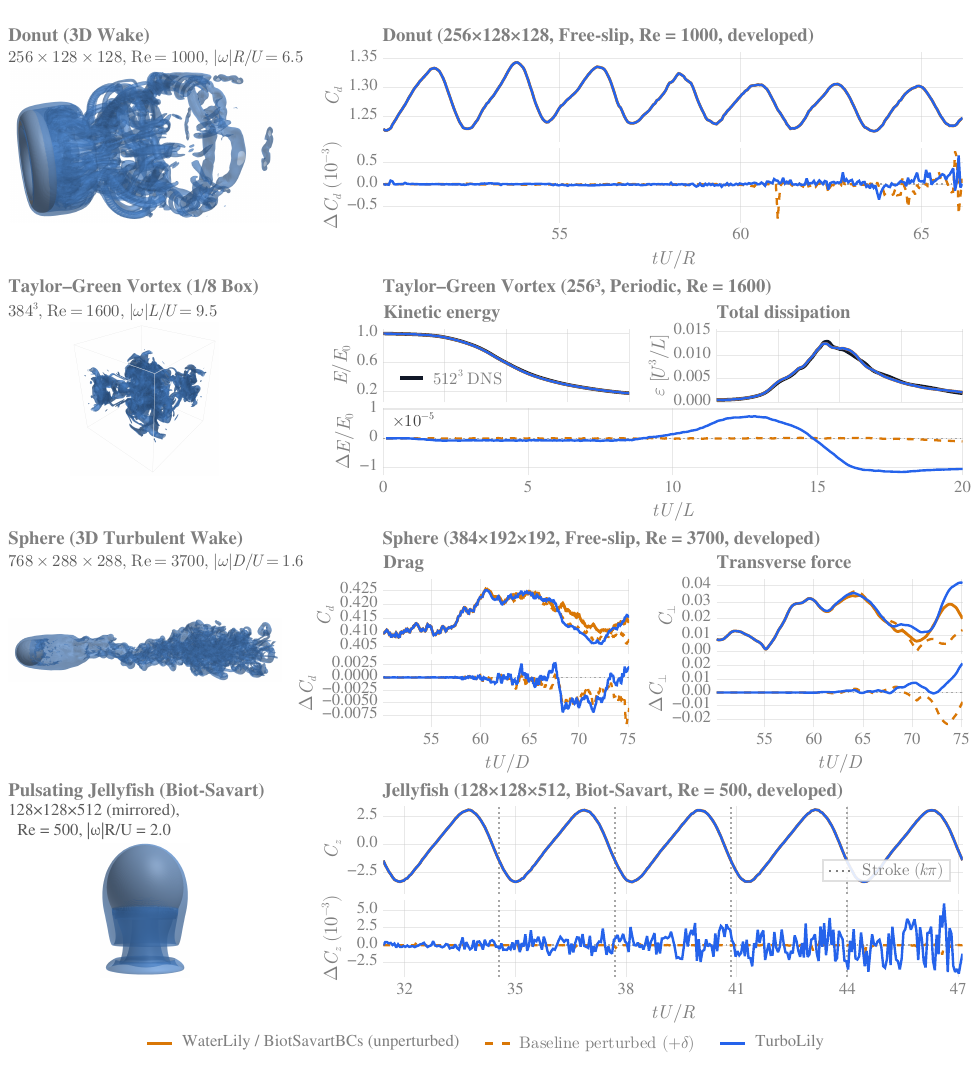}
    \caption{Flow-field visualizations (left) and time-series validation at \texttt{tol=1e-5} (right) of four \texttt{TurboLily.jl} cases against the \texttt{WaterLily.jl}/\texttt{BiotSavartBCs.jl} baseline. Left: vorticity-magnitude isosurfaces with grid size, Reynolds number, and normalized threshold annotated; the TGV and \texttt{sphere} renders show higher-resolution runs at the same Reynolds number, and the jellyfish quarter domain is mirrored for display. Right, top to bottom: \texttt{donut} ($256\times128\times128$, free-slip, $\mathrm{Re}=1000$, restarted from developed flow, $tU/R=50$-$66$) drag $C_d$ and $\Delta C_d$; periodic TGV ($256^3$, $\mathrm{Re}=1600$, $tU/L=0$-$20$) kinetic energy $E/E_0$ against $512^3$ DNS \citep{dairay2017numerical}, dissipation $\varepsilon=-dE/dt$, and $\Delta E/E_0$; \texttt{sphere} ($384\times192\times192$, free-slip, $\mathrm{Re}=3700$, restarted from developed flow, $tU/D=50$-$75$) drag and transverse force with their differences; \texttt{jelly-biotsavart} ($128\times128\times512$, Biot-Savart, $\mathrm{Re}=500$, restarted from developed flow, $tU/R=10\pi$-$15\pi$) axial force $C_z$ and $\Delta C_z$, with stroke-period markers. Orange: \texttt{WaterLily.jl}/\texttt{BiotSavartBCs.jl}; blue: \texttt{TurboLily.jl}; solid: unperturbed; dashed: $\delta$-perturbed initial condition.}
    \label{fig:validation_gallery}
\end{figure}

Figure~\ref{fig:validation_gallery} compares force coefficients and energy time series of four representative 3D flows with the baseline, including DNS reference data for the TGV \citep{dairay2017numerical}. As visible there, the two solvers agree closely. For the sphere, restarted from a developed turbulent wake, the differences between \texttt{TurboLily.jl} and \texttt{WaterLily.jl} grow at the same time and to the same size as those between two \texttt{WaterLily.jl} runs whose initial conditions differ by a small $\delta$-perturbation, as expected for a chaotic flow. For the donut, also restarted from developed flow, the differences stay below those of the $\delta$-perturbed runs. The TGV starts from its initial condition, where the $\delta$-perturbation is largely removed by the first projection and damped by viscosity; here, the differences are instead of the same order as those between two \texttt{WaterLily.jl} runs at different solver tolerances, and they shrink as the tolerance is tightened. For the jellyfish, most of the difference comes from the arbitrary constant in the pressure, which drifts slightly in \texttt{TurboLily.jl} but not in \texttt{BiotSavartBCs.jl}. Because the discrete surface normals of the thin bell do not sum exactly to zero, this constant enters the computed force. Removing the mean pressure before computing the force reduces the difference by about 2.8$\times$, bringing it close to, though still somewhat above, the $\delta$-perturbation spread.

\begin{figure}
    \centering
    \includegraphics[width=\linewidth]{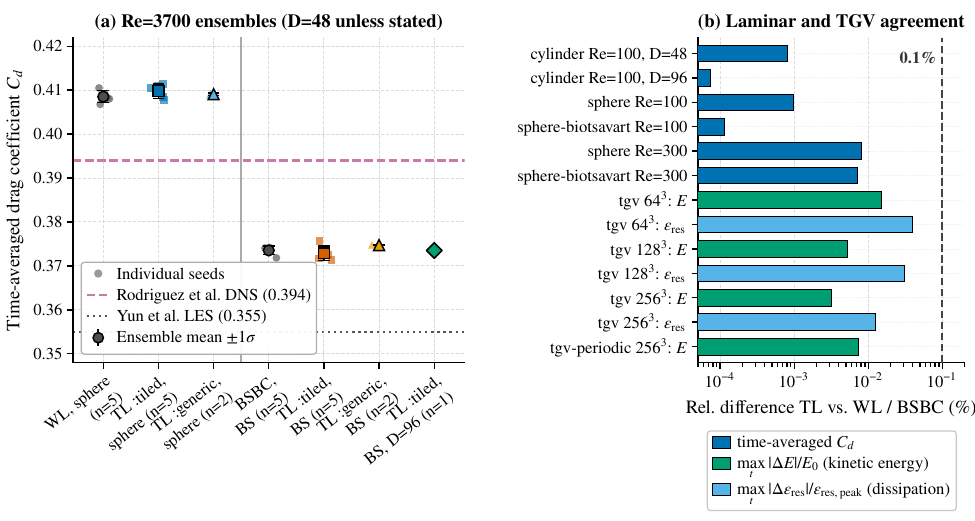}
    \caption{Comparison with the baseline and reference data on GH200. WL, BSBC, and TL denote \texttt{WaterLily.jl}, \texttt{BiotSavartBCs.jl}, and \texttt{TurboLily.jl}; \texttt{sphere} uses a free-slip box (compared with WL), \texttt{sphere-biotsavart} open-domain Biot-Savart conditions (compared with BSBC), and \texttt{cylinder} is here a 2D static cylinder. $D$ is the body diameter in grid cells (48 unless stated). (a) Time-averaged drag of the turbulent sphere at $\mathrm{Re}=3700$ over $t=50$-$150$ for $\delta$-perturbed ensembles ($n$ members, including one unperturbed run); small markers are individual runs, large markers indicate the ensemble mean $\pm 1\sigma$, shown with reference DNS \citep{rodriguez2011direct} and LES \citep{yun2006vortical} values. (b) Relative difference between TL and the reference, all below 0.1\%: time-averaged $C_d$ for the laminar cases, and, for the TGV at $\mathrm{Re}=1600$, the maximum over time of the kinetic-energy difference and of the resolved-dissipation difference (normalized by its peak). \texttt{tgv} $N^3$ denotes the symmetric 1/8 subdomain with $N^3$ cells, \texttt{tgv-periodic} the full periodic domain.}
    \label{fig:validation_ensembles}
\end{figure}

Longer runs on GH200 (Table~\ref{tab:validation}, Figure~\ref{fig:validation_ensembles}) confirm the agreement across laminar, transitional, and turbulent-wake regimes: laminar force coefficients agree to four significant digits, TGV energy and dissipation at $256^3$ agree to within 0.02\%, and the turbulent-sphere drag agrees within the ensemble spread. The offsets of both solvers from unbounded DNS ($C_d \approx 0.394$ \citep{rodriguez2011direct}) and LES ($C_d \approx 0.355$ \citep{yun2006vortical}) are shared and reflect domain blockage and finite implicit-LES resolution.

\begin{table}
    \centering
    \footnotesize
    \caption{Comparison of \texttt{TurboLily.jl} with its baseline (\texttt{WaterLily.jl} for free-slip cases, \texttt{BiotSavartBCs.jl} for Biot-Savart cases) on GH200. Both TGV cases use $256^3$ cells at $\mathrm{Re}=1600$ (\texttt{tgv} in a 1/8 box), and both spheres $\mathrm{Re}=3700$. Turbulent-sphere drag values are means $\pm$ one standard deviation over 5-member ensembles for $t=50$-$150$; the differences are well within one standard deviation.}
    \label{tab:validation}
    \begin{tabular}{lp{3.0cm}lll}
\toprule
Case & Quantity & Baseline & \texttt{TurboLily.jl} & Rel.\ difference \\
\midrule
\texttt{tgv} & peak resolved dissipation & 0.011549 & 0.011549 & $<0.01\%$ \\
\texttt{tgv} & peak total dissipation & 0.012707 & 0.012706-0.012707 & $<0.01\%$ \\
\texttt{tgv} & kinetic energy (max over time) & -- & -- & 0.003\% \\
\texttt{tgv-periodic} & peak total dissipation & 0.012431 & 0.012433 & 0.016\% \\
\texttt{tgv-periodic} & kinetic energy (max over time) & -- & -- & 0.0074\% \\
\texttt{sphere} & mean $C_d$ & $0.4085 \pm 0.0014$ & $0.4098 \pm 0.0017$ & 0.3\% \\
\texttt{sphere-biotsavart} & mean $C_d$ & $0.3735 \pm 0.0010$ & $0.3729 \pm 0.0017$ & 0.2\% \\
\bottomrule
\end{tabular}
\end{table}

\subsection{Speedup Attribution, Roofline Analysis, and V-Cycle Sensitivity}\label{sec:attribution}

\begin{figure}
    \centering
    \includegraphics[width=\linewidth]{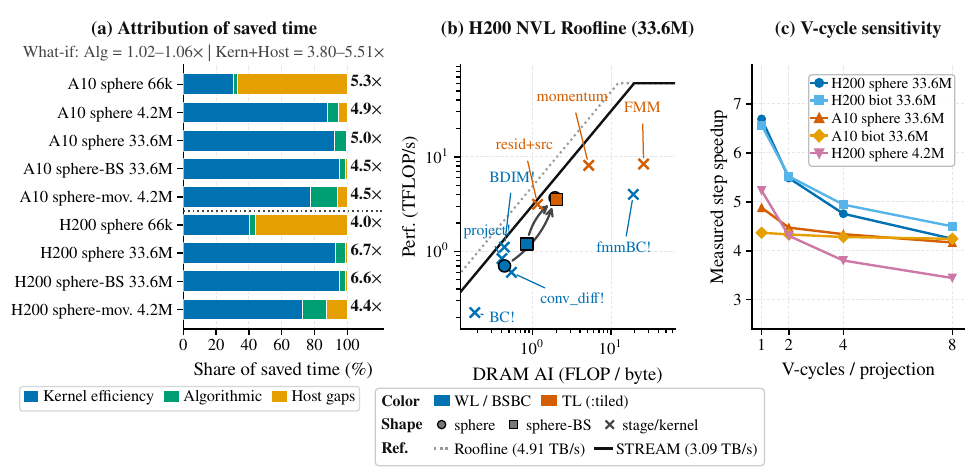}
    \caption{Speedup attribution, H200 NVL roofline analysis, and multigrid sensitivity. (a) Share of saved step time attributed to kernel efficiency, algorithmic work-skipping, and host and launch overhead on A10 and H200 NVL, from 66k to 33.6M cells; labels give the GPU, the case (see text), and the number of cells, and the numbers on the right are the corresponding speedups. (b) H200 NVL roofline at 33.6M cells, comparing \texttt{WaterLily.jl}/\texttt{BiotSavartBCs.jl} with \texttt{TurboLily.jl} (\texttt{:tiled}) for the full step (large markers, \texttt{sphere} and \texttt{sphere-biotsavart}) and for individual stages and kernels (crosses), against the measured memory-bandwidth limit (STREAM). (c) Measured time-step speedup as a function of the number of multigrid V-cycles per projection (1-8), on H200 NVL and A10.}
    \label{fig:attribution_roofline}
\end{figure}

The attribution, roofline model, and V-cycle analyses of this section use a dedicated setup, separate from the 17 suite cases of Table~\ref{tab:benchmark_cases}, so that grid size can be varied at fixed physics: a sphere at $\mathrm{Re}=3700$ on $n\times n/2\times n/2$ grids with $n\in\{64,128,256,512\}$ (66k to 33.6M cells; sphere diameter $n/4$). Four variants are used: \texttt{sphere} (free-slip box with uniform inflow), \texttt{sphere-biotsavart} (Biot-Savart open-domain BCs), \texttt{sphere-moving} (as \texttt{sphere}, with the body oscillating transversally to the flow with an amplitude of a quarter diameter), and \texttt{sphere-biotsavart-moving} (the same oscillating sphere with Biot-Savart open-domain BCs). In Figure~\ref{fig:attribution_roofline}, labels give the GPU, the case, and the number of cells.

Figure~\ref{fig:attribution_roofline}a splits the saved step time on A10 and H200 NVL into three parts: kernel efficiency, algorithmic work-skipping, and host and launch overhead. Work-skipping covers changes that avoid computations without changing the result, such as updating the immersed-body geometry only near the body, computing residual norms only at boundary cells, computing vorticity only where the Biot-Savart condition needs it, and solving for pressure in physical units. Applied alone to the baseline, these give 1.02-1.06$\times$ on static grids and 1.09-1.15$\times$ on moving bodies at 4.2M cells and above, while kernel and host efficiency alone give 3.80-5.51$\times$ and 2.83-3.46$\times$. Measured the other way round, by removing each change from the final code, the same work-skipping is worth considerably more (1.14-1.56$\times$ on the A10), because the time it saves is then a larger fraction of a much shorter step. In this split, kernel efficiency also includes the solver changes, that is, the split-precision multigrid smoothing and the splitting of FMM source lines around the near-field hole, besides kernel fusion (including the solver's residual-source fusion), the compressed Poisson stencil, face-list BDIM, block shapes tuned to the L2 cache, and 32-bit indexing. Most of these could in principle be written in a portable framework such as \texttt{KernelAbstractions.jl}, but at the cost of larger kernels that no longer follow the equations directly, and of \texttt{WaterLily.jl}'s generality and dynamic-type features (such as \texttt{ForwardDiff.jl} compatibility). In addition, the warp-level tiling of the \texttt{:tiled} backend and the CUDA graphs are features specific to the CUDA ecosystem.

At 4.2M cells and above, kernel efficiency accounts for 77-96\% of the saved time on A10 and 73-95\% on H200 NVL, work-skipping for 4-17\% and 2-15\%, and host and launch overhead for less than 6\% and 1-13\%. On the smallest grids (66k cells), host and launch overhead accounts for 24-67\% of the saved time, and for more than half in the free-slip sphere.

Table~\ref{tab:phases} breaks down the H200 NVL step time by solver phase, together with each phase's DRAM traffic, arithmetic intensity, and achieved bandwidth. The largest gains are in BDIM (17-19$\times$), the momentum step (12$\times$), where fusion raises the arithmetic intensity from 0.5 to 5.2~FLOP/B, and the FMM (10.5$\times$). The projection improves least (2.1-2.3$\times$) and now takes the largest share of the remaining time of \texttt{TurboLily.jl}. Because some fused kernels of \texttt{TurboLily.jl} span several phases, part of the residual and multigrid work is counted under the projection; merging these phases still gives only about 2.6$\times$ for the sphere.

\begin{table}
    \centering
    \footnotesize
    \setlength{\tabcolsep}{3.5pt}
    \caption{Per-phase Nsight Compute breakdown on H200 NVL at 33.6M cells (\(512\times256\times256\)), comparing \texttt{WaterLily.jl}/\texttt{BiotSavartBCs.jl} (BSBC) with \texttt{TurboLily.jl} (\texttt{:tiled}). Reported per phase are GPU kernel time per step (ms), DRAM traffic (bytes/cell), arithmetic intensity (AI, FLOP/B), achieved DRAM bandwidth as a percentage of the measured STREAM triad bandwidth (3.09~TB/s), and kernel-time speedup. Several fused \texttt{TurboLily.jl} kernels span multiple phases, so per-phase boundaries are approximate.}
    \label{tab:phases}
    \begin{tabular}{lrrrr@{\hspace{7pt}\hspace{1.2em}}rrrrr}
        \toprule
        & \multicolumn{4}{c}{\texttt{WaterLily.jl} / BSBC} & \multicolumn{4}{c}{\texttt{TurboLily.jl} (\texttt{:tiled})} & \\
        \cmidrule(lr){2-5}\cmidrule(lr){6-9}
        Phase & ms & B/cell & AI & \%\,ST & ms & B/cell & AI & \%\,ST & Sp. \\
        \midrule
        \multicolumn{10}{l}{\textit{(a) Free-slip \texttt{sphere}}} \\
        Momentum & 16.27 & 543.1 & 0.54 & 36.2 & 1.38 & 63.2 & 5.18 & 49.7 & 11.8$\times$ \\
        BDIM & 4.92 & 290.2 & 0.35 & 64.0 & 0.29 & 7.3 & 1.81 & 27.8 & 17.1$\times$ \\
        Projection & 3.79 & 204.9 & 0.44 & 58.8 & 1.82 & 130.8 & 1.34 & 77.9 & 2.1$\times$ \\
        Multigrid smoothing & 6.57 & 452.4 & 0.35 & 74.7 & 1.20 & 67.4 & 0.74 & 61.1 & 5.5$\times$ \\
        Residual and norms & 1.12 & 89.6 & 0.47 & 87.2 & 0.06 & 0.1 & 0.31 & 1.7 & 19.8$\times$ \\
        Restriction and prolongation & 2.05 & 90.1 & 0.56 & 47.6 & 0.62 & 34.6 & 1.06 & 60.9 & 3.3$\times$ \\
        Biot-Savart vorticity & -- & -- & -- & -- & -- & -- & -- & -- & -- \\
        FMM & -- & -- & -- & -- & -- & -- & -- & -- & -- \\
        Boundary conditions and other & 0.76 & 23.0 & 0.22 & 33.0 & 0.19 & 12.7 & 0.52 & 73.8 & 4.1$\times$ \\
        \cmidrule(lr){1-10}
        Total (GPU kernels) & 35.47 & 1693.4 & 0.44 & 51.8 & 5.55 & 316.2 & 1.93 & 61.8 & 6.39$\times$ \\
        \midrule
        \multicolumn{10}{l}{\textit{(b) Biot-Savart \texttt{sphere-biotsavart}}} \\
        Momentum & 16.28 & 543.1 & 0.54 & 36.2 & 1.37 & 63.1 & 5.19 & 49.9 & 11.9$\times$ \\
        BDIM & 4.93 & 290.2 & 0.35 & 63.9 & 0.26 & 7.3 & 1.80 & 30.7 & 19.0$\times$ \\
        Projection & 3.99 & 222.4 & 0.68 & 60.5 & 1.74 & 127.1 & 1.31 & 79.4 & 2.3$\times$ \\
        Multigrid smoothing & 6.58 & 452.4 & 0.35 & 74.6 & 1.05 & 57.8 & 0.72 & 59.9 & 6.3$\times$ \\
        Residual and norms & 0.29 & 24.9 & 0.25 & 91.7 & 0.11 & 1.8 & 0.48 & 17.5 & 2.7$\times$ \\
        Restriction and prolongation & 2.05 & 90.1 & 0.56 & 47.7 & 0.61 & 34.6 & 1.06 & 61.2 & 3.3$\times$ \\
        Biot-Savart vorticity & 1.91 & 94.8 & 0.90 & 54.0 & 0.76 & 41.7 & 1.29 & 60.0 & 2.5$\times$ \\
        FMM & 5.22 & 23.6 & 27.57 & 4.9 & 0.50 & 4.3 & 16.24 & 9.4 & 10.5$\times$ \\
        Boundary conditions and other & 0.95 & 50.6 & 0.20 & 57.9 & 0.38 & 19.9 & 0.40 & 57.1 & 2.5$\times$ \\
        \cmidrule(lr){1-10}
        Total (GPU kernels) & 42.20 & 1792.1 & 0.84 & 46.1 & 6.77 & 357.7 & 2.01 & 57.4 & 6.24$\times$ \\
        \bottomrule
    \end{tabular}
\end{table}

Nsight Compute profiles of the 33.6M-cell \texttt{sphere} and \texttt{sphere-biotsavart} cases on H200 NVL (Figure~\ref{fig:attribution_roofline}b) show how these gains arise. The device-level speedup factorizes into a memory-traffic ratio and a bandwidth ratio,
\begin{equation}
    \text{speedup}_{\text{device}} = \frac{\text{Bytes}_{\text{WL}}}{\text{Bytes}_{\text{TL}}} \times \frac{\text{BW}_{\text{TL}}}{\text{BW}_{\text{WL}}},
    \label{eqn:roofline_factorization}
\end{equation}
where Bytes is the DRAM traffic per time step and BW the achieved DRAM bandwidth of each code. Moving from \texttt{WaterLily.jl} to \texttt{:generic} cuts DRAM traffic by 5.6$\times$ (from 1693 to 305~B/cell on \texttt{sphere}), mainly through kernel fusion and the split-precision multigrid, while the achieved bandwidth drops slightly because the fused momentum kernel becomes limited by instruction issue. Moving to \texttt{:tiled} leaves the traffic nearly unchanged but removes redundant work through warp shuffles and precomputed FMM tables, raising the achieved bandwidth by about 40\%, to 62\% of the bandwidth measured with the STREAM triad benchmark \citep{mccalpin1995stream}, which streams large arrays through memory and gives a practically attainable bandwidth limit (66-88\% for individual streaming kernels). At this arithmetic intensity, the full step runs within about 1.7$\times$ of the memory-bandwidth limit, so most of the remaining headroom lies in moving fewer bytes rather than in computing faster. The stage-level crosses show that fusion moves the momentum kernel of \texttt{TurboLily.jl} to a much higher arithmetic intensity than the separate convection-diffusion stage of the reference.

Finally, our developed-flow checkpoints need only one multigrid V-cycle per projection, whereas stiffer transients and moving bodies need more. Forcing up to eight V-cycles, where the single-cycle fusion no longer applies, reduces but does not remove the gain: \texttt{TurboLily.jl} remains 3.4-4.5$\times$ faster at eight V-cycles (Figure~\ref{fig:attribution_roofline}c).

\subsection{Discussion}

\paragraph{Readability, specialization, and hardware sensitivity.}
Most of the restructuring in \texttt{TurboLily.jl} could in principle be written in a portable, high-level framework, but the resulting fused kernels are longer and less directly tied to the equations than the one-operator-per-kernel style of \texttt{WaterLily.jl}. The limiting factor is thus less the portability layer than how far the readable code can move away from the mathematics before it stops serving as a reference. Whether such code feels obscure is partly subjective, since what is transparent to a GPU-performance specialist may be opaque to a domain scientist. In \texttt{TurboLily.jl}, packed bitflags, warp-aggregated face lists, and fused kernels obscure the underlying PDEs for most domain scientists, and differentiability is lost. Since the agents worked without any readability constraint, \texttt{TurboLily.jl} should not be taken as a measure of how unreadable fast code must be: much of the same restructuring could probably be expressed more readably, for example as a few well-documented fused kernels, had readability been an explicit objective, which we have not tested. One could also argue that a well-tuned Level-2 code, possibly written with AI assistance, could capture much of this speedup without a separate Level-3 layer. This is a legitimate difference in engineering philosophy, but it requires GPU-programming expertise that is often disjoint from domain knowledge, and it moves the scientific code itself away from the mathematics.

The architecture-specific layer adds a smaller and less general gain. The \texttt{:tiled} backend helps on HBM GPUs but not on average on the A10; block shapes tuned for small L2 caches help the A10 and RTX~2080~Ti but have no effect on GH200; and one fused kernel suffered a 2.6$\times$ slowdown specific to the older Turing architecture (\texttt{sm\_75}). The best choices thus depend on the GPU and the problem size, which favors regenerating specialized code for each target over maintaining a single hand-tuned version, or implementing a sophisticated autotuning procedure. \texttt{WaterLily.jl} remains general-purpose and readable, whereas \texttt{TurboLily.jl} is specialized to NVIDIA CUDA and the code is lower level and more complex than \texttt{WaterLily.jl}.

\paragraph{Economic viability, two-codebase drift, and disposable artifacts.}
We do not claim that agentic AI outperforms an expert human CUDA engineer on an isolated kernel. Rather, agentic AI makes maintaining and regenerating such hardware-specific implementations economically viable for a single steering researcher who is not a GPU programming expert (the cost is a few steering prompts over $\sim$1 work-week and $\sim$300~USD in token costs) without sacrificing the clean baseline that remains untouched by agentic AI during the optimization loop. Historically, two-codebase approaches failed because hand-tuned backends drifted whenever the reference physics evolved. With low-cost agentic regeneration, the specialized backend can be updated or regenerated on demand from the trusted baseline. Although repeated agentic rewrites are non-deterministic in code structure, this is acceptable when Level-3 code is treated like a compiled artifact would be: only hardware-benchmarked speed and baseline correctness through V\&V tests matter, while archiving the generated commit preserves reproducibility. When an edge-case failure appears on a newly encountered configuration, the workflow falls back to the human-readable baseline, adds the failing case as a regression test, and lets the agentic loop fix or regenerate the backend (as demonstrated when resolving a thin-grid buffer overrun and odd-periodic smoother race). \texttt{TurboLily.jl} covers the core interfaces of \texttt{WaterLily.jl} and \texttt{BiotSavartBCs.jl} with two backends ($\sim$7.2k lines). It was motivated by a project that needed many repeated runs of a sphere setup with Biot-Savart boundary conditions, where a modest optimization effort pays off over many simulations; the broader coverage was added so that all 17 benchmark cases could be compared.

\paragraph{Coding to understand, compiler boundaries, and algorithmic research.}
Kristen Nygaard emphasized that ``to program is to understand'' \citep{nygaard-1986}, warning against delegating all programming to opaque automation. Role separation preserves this principle: humans continue ``coding to understand'' in the readable, verified and validated Level-2 baseline, while delegating ``coding for hardware speed'' to Level-3 agentic AI. This also clarifies why we depart from purely natural-language specification (``the hottest new programming language is English'' \citep{karpathy-english}): for complex numerical physics, human-written verified and validated code remains the gold standard against which AI must be anchored. In addition, there is still a significant amount of human expertise and physics understanding that goes into designing and selecting numerical schemes and algorithms, and this is often still an aspect the numerical simulation scientist wants to keep under human control and understanding. In this regard, the discretization and the overall methods, such as BDIM, the Biot-Savart boundary conditions, and the force computation, are unchanged; the gains come from how the discrete equations are solved and implemented. They are orthogonal to (and should not replace) fundamental algorithmic and numerical-method research, which also has the potential of providing large compounding gains (historically, such algorithmic and numerical-method improvements, in the sense of practically useful reductions in operation count or constant factors rather than asymptotically optimal but impractical ``galactic'' algorithms, have arguably provided speedup equal to or higher than the pure Moore-law-driven compute power increase, though this is task-dependent and a jagged improvement track \citep{bentley1984programming,slotnick2014cfd,dongarra2020numerical,sherry2021fast}).

\paragraph{Implications for legacy codes and limitations.}
We anticipate that given our empirical finding of a 4.5-5.4$\times$ geometric mean speedup over an already lean, GPU-native Julia solver, decades-old Fortran and C++ multi-physics, fluid dynamics, weather, and climate models (often structured around separate human-readable parameterization sweeps streaming identical arrays) may hold substantial headroom. Even a modest 1.5-2$\times$ speedup under strict V\&V constraints would yield major energy and compute savings at operational high-performance computing (HPC) scale (see Section~\ref{sec:speedups}). Scaling the workflow to codebases of 100k+ lines with MPI communication, global mutable state, I/O bottlenecks, and sparse test coverage remains open: \texttt{WaterLily.jl} ($\sim$2k lines) and \texttt{TurboLily.jl} ($\sim$7.2k lines) fit within a single agent's context, and our evaluation covers only NVIDIA CUDA, leaving AMD, Intel, Apple, and CPU targets for future work. Larger codes will more plausibly need hierarchical, multi-agent workflows that delegate well-scoped modules behind verified interfaces, as in more systematic agentic frameworks such as ATHENA \citep{toscanoATHENAAgenticTeam2026}. However, one should also note that a contributing reason for the size of older codebases is often related to hand-written optimization, support for many different data storage formats, and other aspects not related to the core algorithms and functionalities. In our experience, the dynamic core and parameterizations of most solvers are usually inherently (hand-written optimizations etc apart) less complex than what the lines of code metrics would suggest - adopting the approach we suggest here may, therefore, help make the non-optimized human-readable codebase versions smaller and better readable.

\section{Conclusion}
\label{sec:conclusion}

Agentic AI alters the cost-benefit balance of hardware-specific optimization: expert-level micro-tuning is no longer bottlenecked by scarce human engineering time. By separating roles (humans write readable, verified and validated code (``coding to understand'') that serves as the trusted baseline, while agentic AI generates low-level specialized code that is harder to read and more brittle on different hardware), scientific computing can move beyond ``write readable code and trust the compiler'' to: \emph{write readable code and use it to generate the validated baseline output, let the AI and compiler specialize for the target hardware, and compare against the verified and validated baseline to check correctness}.

We demonstrate this on incompressible computational fluid dynamics (CFD), where an agentic CUDA rewrite (\texttt{TurboLily.jl}) of a GPU-native, fast, kernel-abstraction-based Julia solver (\texttt{WaterLily.jl} with \texttt{BiotSavartBCs.jl}) achieves 3-10$\times$ shorter step times across 17 standard benchmark cases on four NVIDIA GPUs, typically around 5$\times$, and up to 6.7$\times$ on grids of up to 509.6M cells, while agreeing with the baseline within solver tolerance and chaotic-ensemble spread. Because the task is anchored to a verifiable baseline and the specialized backend is treated as a disposable, near-single-use artifact regenerated on demand, there is no need to enforce human readability in the AI-generated (Level-3 in our nomenclature) code, avoiding the traditional two-codebase drift while enabling aggressive hardware optimization.

This challenges the common practice of writing clean, readable code in high-level abstractions and relying on libraries and compilers for performance. Most of the speedup comes from restructuring the computation (fusing kernels, reducing memory traffic, skipping work that cannot change the result) and from changes to the solver algorithm, which could in principle be written in portable code but no longer follow the equations directly. Features specific to the CUDA ecosystem add a further, hardware-dependent gain on top.

Future work can include extending this approach to multi-GPU and MPI-distributed solvers (tuning communication-computation overlap, NVLink, and InfiniBand), taking weather, ocean, and climate models that have recently been ported to GPUs \citep{koldunov2026ocean,hoshino2026validation} from Level~2 to Level~3, for example by fusing consecutive parameterization sweeps, and exploring formal verification certificates such as Lean-verified numerical kernels (\texttt{julia-in-lean} \citep{cranmer2026julialean}) as an additional, formal certificate of correctness. Going further below the CUDA level, as done for the communication kernels of DeepSeek-V3 \citep{deepseek2024v3}, could also bring further gains. Finally, the speedups here come from solving and implementing known numerical methods more efficiently. They complement, rather than replace, fundamental research into numerical methods, such as better discretizations, solvers, and algorithms.

\section*{Acknowledgments and Disclosures}

\paragraph{CRediT authorship contribution statement.}
Conceptualization: JR, KH. Methodology: KH, JR. Software: KH, BF. Validation: KH, BF. Investigation: KH, JR. Writing, original draft: JR. Writing, review and editing: all.

\paragraph{Funding acknowledgments}
BF acknowledges the financial support of the Dutch Research Council (NWO) Veni Talent Programme for the FastFlows project (file number 21886) under the grant ID \href{https://doi.org/10.61686/TPHBS84265}{doi.org/10.61686/TPHBS84265}.

\paragraph{LLM disclosure.}
Agentic AI coding tools (\texttt{Claude Code} and \texttt{Antigravity CLI}) were used to generate and optimize \texttt{TurboLily.jl} under human steering and automated baseline verification, and LLM-powered tools were used to assist with LaTeX drafting and language editing of this manuscript. All scientific content, claims, and results were the product of the authors' work with the help of AI, and have been verified and quality-controlled by the authors.

\bibliographystyle{plainnat}

\bibliography{references.bib}

@article{yi2024study,
  title={A study of performance programming of cpu, gpu accelerated computers and simd architecture},
  author={Yi, Xinyao},
  journal={arXiv preprint arXiv:2409.10661},
  year={2024}
}

@article{lamarca1999influence,
  title={The influence of caches on the performance of sorting},
  author={LaMarca, Anthony and Ladner, Richard E},
  journal={Journal of Algorithms},
  volume={31},
  number={1},
  pages={66--104},
  year={1999},
  publisher={Elsevier}
}

@article{leppanen2022cross,
  title={Cross-vendor programming abstraction for diverse heterogeneous platforms},
  author={Lepp{\"a}nen, Topi and Lotvonen, Atro and J{\"a}{\"a}skel{\"a}inen, Pekka},
  journal={Frontiers in Computer Science},
  volume={4},
  pages={945652},
  year={2022},
  publisher={Frontiers Media SA}
}

@article{klepl2024abstractions,
  title={Abstractions for C++ code optimizations in parallel high-performance applications},
  author={Klepl, Ji{\v{r}}{\'\i} and {\v{S}}melko, Adam and Rozsypal, Luk{\'a}{\v{s}} and Kruli{\v{s}}, Martin},
  journal={Parallel Computing},
  volume={121},
  pages={103096},
  year={2024},
  publisher={Elsevier}
}

@misc{karpathy2026autoresearch,
  author       = {Karpathy, Andrej},
  title        = {autoresearch: AI agents running research on single-GPU nanochat training automatically},
  year         = {2026},
  publisher    = {GitHub},
  journal      = {GitHub repository},
  howpublished = {\url{https://github.com/karpathy/autoresearch}}
}

@misc{koldunov2026ocean,
	title = {An {Ocean} {Model} {Ported} by a {Large} {Language} {Model}: {Experience} and {Lessons} from {FESOM2} ({Fortran} to {C} to {C}++/{Kokkos})},
	shorttitle = {An {Ocean} {Model} {Ported} by a {Large} {Language} {Model}},
	url = {http://arxiv.org/abs/2606.11356},
	doi = {10.48550/arXiv.2606.11356},
	urldate = {2026-12-08},
	publisher = {arXiv},
	author = {Koldunov, Nikolay V. and Cheedela, Suvarchal K. and Danilov, Sergey and Sidorenko, Dmitry and Beyer, Sebastian and Jung, Thomas},
	month = jun,
	year = {2026},
	note = {arXiv:2606.11356 [physics.ao-ph]},
}

@book{temam2001navier,
  title={Navier--Stokes equations: theory and numerical analysis},
  author={Temam, Roger},
  volume={343},
  year={2001},
  publisher={American Mathematical Society}
}

@article{WeymouthFont2025,
    author = {G.D. Weymouth and B. Font},
    title = {WaterLily.jl: A differentiable and backend-agnostic Julia solver for incompressible viscous flow around dynamic bodies},
    doi = {10.1016/j.cpc.2025.109748},
    journal = {Computer Physics Communications},
    year = {2025},
    volume = {315},
    pages = {109748},
}

@misc{weymouth2024biot,
  title = {Using {{Biot-Savart}} Boundary Conditions for Unbounded External Flow on {{Eulerian}} Meshes},
  author = {Weymouth, Gabriel D. and Lauber, Marin},
  year = 2025,
  month = mar,
  number = {arXiv:2404.09034},
  eprint = {2404.09034},
  primaryclass = {physics.flu-dyn},
  publisher = {arXiv},
  doi = {10.48550/arXiv.2404.09034},
  archiveprefix = {arXiv}
}

@misc{Churavy_KernelAbstractions_jl,
author = {Churavy, Valentin},
license = {MIT},
title = {{KernelAbstractions.jl}},
url = {https://github.com/JuliaGPU/KernelAbstractions.jl},
doi = {10.5281/zenodo.4021259}
}

@phdthesis{Churavy2024,
  title={Language Evolution for Parallel and Scientific Computing},
  author={Churavy, Valentin},
  year={2024},
  school={Massachusetts Institute of Technology}
}

@article{williams2009roofline,
  title={Roofline: an insightful visual performance model for multicore architectures},
  author={Williams, Samuel and Waterman, Andrew and Patterson, David},
  journal={Communications of the ACM},
  volume={52},
  number={4},
  pages={65--76},
  year={2009},
  publisher={ACM, New York, NY, USA}
}

@article{dairay2017numerical,
  title={Numerical dissipation vs. subgrid-scale modelling for large eddy simulation},
  author={Dairay, Thibault and Lamballais, Eric and Laizet, Sylvain and Vassilicos, John Christos},
  journal={Journal of Computational Physics},
  volume={337},
  pages={252--274},
  year={2017},
  publisher={Elsevier}
}

@article{rodriguez2011direct,
  title={Direct numerical simulation of the flow over a sphere at Re= 3700},
  author={Rodriguez, Ivette and Borell, Ricard and Lehmkuhl, Oriol and Segarra, Carlos D Perez and Oliva, Assensi},
  journal={Journal of Fluid Mechanics},
  volume={679},
  pages={263--287},
  year={2011},
  publisher={Cambridge University Press}
}

@article{yun2006vortical,
  title={Vortical structures behind a sphere at subcritical Reynolds numbers},
  author={Yun, Giwoong and Kim, Dongjoo and Choi, Haecheon},
  journal={Physics of Fluids},
  volume={18},
  number={1},
  year={2006},
  publisher={AIP Publishing}
}

@inproceedings{nygaard-1986,
  author    = {Nygaard, Kristen},
  title     = {Program Development as a Social Activity},
  booktitle = {Information Processing 86: Proceedings of the IFIP 10th World Computer Congress},
  editor    = {Kugler, H.-J.},
  year      = {1986},
  pages     = {189--198},
  publisher = {Elsevier Science Publishers B.V. (North-Holland)},
  address   = {Dublin, Ireland}
}

@misc{karpathy-english,
  author       = {Karpathy, Andrej},
  title        = {The hottest new programming language is English},
  year         = {2023},
  month        = jan,
  day          = {24},
  howpublished = {X (formerly Twitter)},
  url          = {https://x.com/karpathy/status/1617979122625712128},
  note         = {Accessed: 2026-12-11}
}

@article{bentley1984programming,
  title={Programming pearls: algorithm design techniques},
  author={Bentley, Jon},
  journal={Communications of the ACM},
  volume={27},
  number={9},
  pages={865--873},
  year={1984},
  publisher={ACM, New York, NY, USA}
}

@techreport{slotnick2014cfd,
  title={CFD vision 2030 study: a path to revolutionary computational aerosciences},
  author={Slotnick, Jeffrey P and Khodadoust, Abdollah and Alonso, Juan and Darmofal, David and Gropp, William and Lurie, Elizabeth and Mavriplis, Dimitri J},
  number={NASA/CR-2014-218178},
  year={2014}
}

@article{dongarra2020numerical,
  title={Numerical algorithms for high-performance computational science},
  author={Dongarra, Jack and Grigori, Laura and Higham, Nicholas J},
  journal={Philosophical transactions. Series A, Mathematical, physical, and engineering sciences},
  volume={378},
  number={2166},
  pages={20190066},
  year={2020}
}

@article{sherry2021fast,
  title={How fast do algorithms improve?[point of view]},
  author={Sherry, Yash and Thompson, Neil C},
  journal={Proceedings of the IEEE},
  volume={109},
  number={11},
  pages={1768--1777},
  year={2021},
  publisher={IEEE}
}

@misc{toscanoATHENAAgenticTeam2026,
	title = {{ATHENA}: {Agentic} {Team} for {Hierarchical} {Evolutionary} {Numerical} {Algorithms}},
	shorttitle = {{ATHENA}},
	url = {http://arxiv.org/abs/2512.03476},
	doi = {10.48550/arXiv.2512.03476},
	urldate = {2026-12-07},
	publisher = {arXiv},
	author = {Toscano, Juan Diego and Chen, Daniel T. and Karniadakis, George Em},
	month = jun,
	year = {2026},
	note = {arXiv:2512.03476 [cs.LG]},
}

@article{ragan-kelleyHalideDecouplingAlgorithms2017,
	title = {Halide: decoupling algorithms from schedules for high-performance image processing},
	volume = {61},
	issn = {0001-0782},
	shorttitle = {Halide},
	url = {https://dl.acm.org/doi/10.1145/3150211},
	doi = {10.1145/3150211},
	number = {1},
	urldate = {2026-12-07},
	journal = {Communications of the ACM},
	author = {Ragan-Kelley, Jonathan and Adams, Andrew and Sharlet, Dillon and Barnes, Connelly and Paris, Sylvain and Levoy, Marc and Amarasinghe, Saman and Durand, Frédo},
	month = dec,
	year = {2017},
	pages = {106--115},
}

@misc{zhangKernelBenchVerifiedLLMGeneratedKernels2026,
	title = {{KernelBench}-{Verified}: {Do} {LLM}-{Generated} {Kernels} {Actually} {Beat} {PyTorch}?},
	shorttitle = {{KernelBench}-{Verified}},
	url = {http://arxiv.org/abs/2607.16241},
	doi = {10.48550/arXiv.2607.16241},
	urldate = {2026-10-27},
	publisher = {arXiv},
	author = {Zhang, Yunxiang and Yu, Ping and Wang, Jianyu and Max and Fan and Reed, Julian and Mirhoseini, Azalia and Su, Will},
	month = jun,
	year = {2026},
	note = {arXiv:2607.16241 [cs.LG]
version: 1},
}

@article{bezanson2017julia,
  title   = {Julia: A Fresh Approach to Numerical Computing},
  author  = {Bezanson, Jeff and Edelman, Alan and Karpinski, Stefan and Shah, Viral B.},
  journal = {SIAM Review},
  volume  = {59},
  number  = {1},
  pages   = {65--98},
  year    = {2017},
  doi     = {10.1137/141000671}
}

@article{adams2019lfric,
  title   = {{LFRic}: Meeting the challenges of scalability and performance portability in Weather and Climate models},
  author  = {Adams, S. V. and Ford, R. W. and Hambley, M. and Hobson, J. M. and Kav{\v{c}}i{\v{c}}, I. and Maynard, C. M. and Melvin, T. and M{\"u}ller, E. H. and Mullerworth, S. and Porter, A. R. and Rezny, M. and Shipway, B. J. and Wong, R.},
  journal = {Journal of Parallel and Distributed Computing},
  volume  = {132},
  pages   = {383--396},
  year    = {2019},
  doi     = {10.1016/j.jpdc.2019.02.007}
}

@article{porter2018psykal,
  title   = {Portable multi- and many-core performance for finite-difference or finite-element codes -- application to the free-surface component of {NEMO} ({NEMOLite2D} 1.0)},
  author  = {Porter, Andrew R. and Appleyard, Jeremy and Ashworth, Mike and Ford, Rupert W. and Holt, Jason and Liu, Hedong and Riley, Graham D.},
  journal = {Geoscientific Model Development},
  volume  = {11},
  number  = {8},
  pages   = {3447--3464},
  year    = {2018},
  doi     = {10.5194/gmd-11-3447-2018}
}

@article{luporini2020devito,
  title   = {Architecture and Performance of {Devito}, a System for Automated Stencil Computation},
  author  = {Luporini, Fabio and Louboutin, Mathias and Lange, Michael and Kukreja, Navjot and Witte, Philipp and H{\"u}ckelheim, Jan and Yount, Charles and Kelly, Paul H. J. and Herrmann, Felix J. and Gorman, Gerard J.},
  journal = {ACM Transactions on Mathematical Software},
  volume  = {46},
  number  = {1},
  pages   = {6:1--6:28},
  year    = {2020},
  doi     = {10.1145/3374916}
}

@article{louboutin2019devito,
  title   = {{Devito} (v3.1.0): an embedded domain-specific language for finite differences and geophysical exploration},
  author  = {Louboutin, Mathias and Lange, Michael and Luporini, Fabio and Kukreja, Navjot and Witte, Philipp A. and Herrmann, Felix J. and Velesko, Paulius and Gorman, Gerard J.},
  journal = {Geoscientific Model Development},
  volume  = {12},
  number  = {3},
  pages   = {1165--1187},
  year    = {2019},
  doi     = {10.5194/gmd-12-1165-2019}
}

@article{witherden2014pyfr,
  title   = {{PyFR}: An open source framework for solving advection--diffusion type problems on streaming architectures using the flux reconstruction approach},
  author  = {Witherden, Freddie D. and Farrington, Antony M. and Vincent, Peter E.},
  journal = {Computer Physics Communications},
  volume  = {185},
  number  = {11},
  pages   = {3028--3040},
  year    = {2014},
  doi     = {10.1016/j.cpc.2014.07.011}
}

@article{wozniak2016gimmik,
  title   = {{GiMMiK}---Generating bespoke matrix multiplication kernels for accelerators: Application to high-order Computational Fluid Dynamics},
  author  = {Wozniak, Bartosz D. and Witherden, Freddie D. and Russell, Francis P. and Vincent, Peter E. and Kelly, Paul H. J.},
  journal = {Computer Physics Communications},
  volume  = {202},
  pages   = {12--22},
  year    = {2016},
  doi     = {10.1016/j.cpc.2015.12.012}
}

@misc{deepseek2024v3,
  title         = {{DeepSeek-V3} Technical Report},
  author        = {{DeepSeek-AI}},
  year          = {2024},
  eprint        = {2412.19437},
  archivePrefix = {arXiv}
}

@article{toosi2027veta,
  title   = {Veta and Pola: Two {GPU}-resident high-performance {DNS} solvers developed mainly by {AI} agents},
  author  = {Toosi, Siavash and Schlatter, Philipp},
  journal = {Computers \& Fluids},
  volume  = {324},
  pages   = {107375},
  year    = {2027},
  doi     = {10.1016/j.compfluid.2026.107375}
}

@inproceedings{ouyang2025kernelbench,
  title     = {{KernelBench}: Can {LLMs} Write Efficient {GPU} Kernels?},
  author    = {Ouyang, Anne and Guo, Simon and Arora, Simran and Zhang, Alex L. and Hu, William and R{\'e}, Christopher and Mirhoseini, Azalia},
  booktitle = {Proceedings of the 42nd International Conference on Machine Learning (ICML)},
  year      = {2025}
}

@misc{novikov2025alphaevolve,
  title         = {{AlphaEvolve}: A coding agent for scientific and algorithmic discovery},
  author        = {Novikov, Alexander and others},
  year          = {2025},
  eprint        = {2506.13131},
  archivePrefix = {arXiv}
}

@misc{lange2025robust,
  title         = {Towards Robust Agentic {CUDA} Kernel Benchmarking, Verification, and Optimization},
  author        = {Lange, Robert Tjarko and Sun, Qi and Prasad, Aaditya and Faldor, Maxence and Tang, Yujin and Ha, David},
  year          = {2025},
  eprint        = {2509.14279},
  archivePrefix = {arXiv}
}

@inproceedings{nichols2024parallel,
  title     = {Can Large Language Models Write Parallel Code?},
  author    = {Nichols, Daniel and Davis, Joshua H. and Xie, Zhaojun and Rajaram, Arjun and Bhatele, Abhinav},
  booktitle = {Proceedings of the 33rd International Symposium on High-Performance Parallel and Distributed Computing (HPDC '24)},
  pages     = {281--294},
  year      = {2024},
  doi       = {10.1145/3625549.3658689}
}

@inproceedings{dhruv2025translation,
  title     = {Leveraging Large Language Models for Code Translation and Software Development in Scientific Computing},
  author    = {Dhruv, Akash and Dubey, Anshu},
  booktitle = {Proceedings of the Platform for Advanced Scientific Computing Conference (PASC '25)},
  pages     = {1--9},
  year      = {2025},
  doi       = {10.1145/3732775.3733572}
}

@misc{hoshino2026validation,
  title         = {Validation-centric {AI}-assisted {GPU} porting of a 250,000+ line legacy weather simulation code},
  author        = {Hoshino, Tetsuya and Kato, Masahiro and Tsuboki, Kazuhisa and Mukunoki, Daichi and Katagiri, Takahiro and Hanawa, Toshihiro},
  year          = {2026},
  eprint        = {2608.13122},
  archivePrefix = {arXiv}
}

@misc{cranmer2026julialean,
  author       = {Cranmer, Miles},
  title        = {Formalizing {Julia} in {Lean}},
  howpublished = {GitHub repository},
  year         = {2026},
  url          = {https://github.com/MilesCranmer/julia-in-lean}
}

@article{mccalpin1995stream,
  author  = {McCalpin, John D.},
  title   = {Memory Bandwidth and Machine Balance in Current High Performance Computers},
  journal = {IEEE Computer Society Technical Committee on Computer Architecture (TCCA) Newsletter},
  pages   = {19--25},
  year    = {1995}
}

@article{trott2021kokkos,
  title={Kokkos 3: Programming model extensions for the exascale era},
  author={Trott, Christian R and Lebrun-Grandi{\'e}, Damien and Arndt, Daniel and Ciesko, Jan and Dang, Vinh and Ellingwood, Nathan and Gayatri, Rahulkumar and Harvey, Evan and Hollman, Daisy S and Ibanez, Dan and others},
  journal={IEEE Transactions on Parallel and Distributed Systems},
  volume={33},
  number={4},
  pages={805--817},
  year={2021},
  publisher={IEEE}
}

@inproceedings{alpay2020sycl,
  title={SYCL beyond OpenCL: The architecture, current state and future direction of hipSYCL},
  author={Alpay, Aksel and Heuveline, Vincent},
  booktitle={Proceedings of the International Workshop on OpenCL},
  pages={1--1},
  year={2020}
}

@inproceedings{wienke2012openacc,
  title={OpenACC—first experiences with real-world applications},
  author={Wienke, Sandra and Springer, Paul and Terboven, Christian and an Mey, Dieter},
  booktitle={European Conference on Parallel Processing},
  pages={859--870},
  year={2012},
  organization={Springer}
}

\appendix

\section{Historical Perspective: Human-Readable Abstractions Versus Machine-Level Work}
\label{app:historical_perspective}

Debates over whether to automate low-level, hardware-oriented translation or have humans manage it directly date back to the earliest days of electronic computing. In a widely cited anecdote recounted by J.~A.~N.~Lee in \emph{Computer Pioneers} (IEEE Computer Society Press, 1995), reproduced, e.g., in compiler lecture notes at \url{https://course.ccs.neu.edu/cs4410sp20/lec_intro_notes.html}:
\begin{quote}
``One of von Neumann's students at Princeton recalled that graduate students were being used to hand assemble programs into binary for their early machine. This student took time out to build an assembler, but when von Neumann found out about it he was very angry, saying that it was a waste of a valuable scientific computing instrument to use it to do clerical work.''
\end{quote}
In the same historical vein, Richard Hamming noted in \emph{The Art of Doing Science and Engineering} (1997 Gordon \& Breach edition, p.~25-26) that when the Symbolic Assembly Program (SAP) first appeared, many experienced programmers initially dismissed it as ``sissy stuff'' compared to hand-coding absolute binary. Over time, however, delegating mechanical, hardware-specific translation to machines became indispensable so that scientists could focus on algorithms and mathematics. In our context, agentic AI extends that delegation one step further: from compiler lowering of portable abstractions to the automated synthesis and verification of hardware-specialized solver code anchored to a human-readable baseline.

\end{document}